\documentclass[11pt]{article}
\usepackage[T1]{fontenc}
\usepackage[utf8]{inputenc}
\usepackage{lmodern}
\usepackage{microtype}
\usepackage[margin=1in]{geometry}
\usepackage{amsmath,amssymb,amsthm}
\usepackage{booktabs}
\usepackage{tabularx}
\usepackage{graphicx}
\usepackage{xcolor}
\usepackage{tikz}
\usetikzlibrary{decorations.pathreplacing,arrows.meta}
\usepackage{placeins}
\usepackage[numbers,sort&compress]{natbib}
\usepackage[hidelinks]{hyperref}
\newcommand{\NumQubits}{108}
\newcommand{\NumBodyInstr}{38{,}376}
\newcommand{\NumDeferred}{133}
\newcommand{\NumTCount}{4{,}552}
\newcommand{\NumSpacetime}{491{,}616}
\newcommand{\StdAxioms}{\texttt{propext}, \texttt{Classical.choice}, \texttt{Quot.sound}}
\newcommand{\NumValidInputs}{16{,}777{,}217}
\newcommand{\NumAtwoChkCases}{128}
\newcommand{\NumCellsTotal}{342}
\newcommand{\NumAccAllSec}{7{,}915}
\newcommand{\AbsErrBound}{\ensuremath{1.25\times10^{-7}}}
\newcommand{\NumDataWires}{50}
\newcommand{\NumAncWires}{58}
\newcommand{\NumOfficialSec}{12{,}743}
\newcommand{\NumSolutionModules}{544}
\newcommand{\OfficialPreludeLines}{1--101}
\newcommand{\lean}[1]{\texttt{#1}}
\newcommand{\RealizesClean}{\lean{RealizesClean\allowbreak Subroutine}}
\newcommand{\NumHMRTotal}{1{,}190}
\newcommand{\NumImmediateRec}{1{,}056}
\newcommand{\NumCrossRec}{129}
\newcommand{\NumTLtwoExact}{127}
\newcommand{\NumTLtwoOpen}{2}
\newcommand{\NumTLtwoViol}{0}
\newcommand{\NumBarrelEnds}{6}
\newcommand{\NumBarrelBadWires}{17}
\newcommand{\NumLiveBarrel}{103}
\newcommand{\NumTLfourViol}{79}
\newcommand{\NumTLfourHold}{24}
\newcommand{\NumJWCondPhase}{7{,}699}
\newcommand{\NumJWPush}{7{,}608}
\newcommand{\NumJWIfLine}{91}
\newcommand{\NumJWSelfEqBoundary}{25}
\newcommand{\NumJWRepaidRec}{130}
\newcommand{\NumJWBoundaryOK}{0}
\newcommand{\NumAtwoAllInputs}{\ensuremath{2^{50}}}
\newcommand{\NumBlocksTotal}{14}
\newcommand{\NumLitShirobokovT}{3{,}698}
\newcommand{\NumLitShirobokovQubits}{100}
\newcommand{\NumPrecisionBits}{25}
\newcommand{\NumVtwoLeanVersion}{4.35.0}
\newcommand{\NumVtwoConstants}{33{,}847}
\newcommand{\NumVtwoLines}{74{,}000}
\newcommand{\NumVtwoDecide}{11{,}135}
\newcommand{\NumVtwoBuildSec}{10{,}761}
\newcommand{\NumVtwoCheckSec}{13{,}717}
\newcommand{\NumVtwoCaseSec}{215}
\newcommand{\NumRepayPhases}{7{,}264}
\newcommand{\NumProofModules}{403}
\newcommand{\NumDecideAll}{12{,}130}
\newcommand{\NumVthreeAnd}{1{,}138}

\newcolumntype{L}{>{\raggedright\arraybackslash}X}
\makeatletter
\renewcommand\section{\@startsection{section}{1}{\z@}{-2.8ex \@plus -1ex \@minus -.2ex}{1.6ex \@plus .2ex}{\normalfont\Large\bfseries}}
\renewcommand\paragraph{\@startsection{paragraph}{4}{\z@}{2.4ex \@plus 1ex \@minus .2ex}{-1em}{\normalfont\normalsize\bfseries}}
\makeatother
\newtheorem{theorem}{Theorem}
\newtheorem{lemma}{Lemma}
\theoremstyle{definition}
\newtheorem{definition}{Definition}
\newcommand{\tr}{\mathrm{tr}}
\newcommand{\run}{\mathrm{run}}
\newcommand{\res}{\mathrm{res}}
\hypersetup{pdftitle={Certifying a Frozen Dynamic Quantum Circuit with Deferred Corrections in Lean},pdfauthor={Jung Jun Park}}

\title{Certifying a Frozen Dynamic Quantum Circuit\\ with Deferred Corrections in Lean}
\author{Jung Jun Park\thanks{The author is employed by a company working in quantum computing. This work was conducted independently, is not part of any project of the author's employer, and used no company resources. The views expressed are the author's own.}\\[2pt]
{\small Independent Researcher, Seoul, Republic of Korea}\\
{\small \texttt{hyok07@gmail.com}}}
\date{}

\begin{document}
\maketitle
\vspace{-2.5em}

\begin{abstract}
Measurement-based uncomputation reduces the cost of fault-tolerant arithmetic circuits: an ancilla is erased by a mid-circuit measurement, and the sign that the measurement may leave on the state is corrected afterwards.
Automated search now finds compact circuits of this kind, but usually checks them only by classical testing.
Existing Lean proofs mostly cover corrections that directly follow their measurement; when a correction is deferred, the gates in between can change the wires on which the sign depends.
We present a framework, built on an existing Lean library, for proving circuits with deferred corrections correct without modifying them.
The framework rests on a single rule: for any well-formed list of classical gates, resets, $X$-measurements and conditional phases, quantum realization of the classical run follows from a condition on that run.
In particular, each measured bit must equal modulo~$2$ the sum of the sign exponents of the later corrections that read its outcome, each evaluated when it runs.
We apply the framework to a \NumQubits{}-qubit, \NumBodyInstr{}-instruction arcsine circuit, frozen before any proof of it, in which \NumDeferred{} measurements have deferred corrections.
Lean verifies the classical condition for every input with clean ancillas, and a solution built on the unmodified circuit passes an arcsine benchmark's official check for correctness and cost.
\end{abstract}

\section{Introduction}

In fault-tolerant quantum computing, $T$ gates are the expensive resource, and arithmetic circuits spend many of them on erasing temporary qubits (ancillas).
Measurement-based uncomputation (MBU) avoids this cost~\cite{jonesLowoverheadConstructionsFaulttolerant2013,gidneyHalvingCostQuantum2018,berryQubitizationArbitraryBasis2019} by measuring and resetting the ancilla instead of reversing the computation that filled it.
The measurement may leave a sign on part of the state, and a cheap gate chosen by the measurement outcome removes it.
We call a sign that has not yet been removed a \emph{phase debt}.
A debt can be repaid immediately or much later~\cite{gidneySpookyPebbleGames2019,kornerupTightBoundsSpooky2025}, and in the latter case a circuit may carry many debts at the same time while its gates change the wires that these debts depend on.

Automated search now produces compact circuits of this kind~\cite{khattarLeveragingVerifiableStructure2026,guDiscoveringStateoftheartQuantum2026}.
For classical testability~\cite{babbushSecuringEllipticCurve2026}, such search uses only operations that map basis states to basis states up to signs, and tests candidates on sampled inputs and outcomes.
Passing such a test is strong evidence of correctness but not a proof.
The specification asks for the exact result on every input, every superposition of inputs and every measurement outcome, and sampling covers only a small part of this.
One also has to trust the tester, and one study reports a draft verifier that would have accepted an incomplete circuit~\cite{crichignoAutomatingQuantumCircuit2026}.
A theorem in a proof assistant such as Lean~\cite{demouraLeanTheoremProver2021} addresses both problems, since its statement covers all inputs and a small kernel checks every step of its proof.
The theorem can also be reused as a verified component of a larger algorithm.

In this paper we ask how such a circuit can be proved correct without modification when its corrections are deferred.
The circuit we study was produced in an earlier stage of this project by a circuit generator and a classical search.
It was tested only classically, and it was \emph{frozen}, i.e.\ fixed by a hash, before any proof of it was attempted.
Its generator defers corrections deliberately, and \NumJWRepaidRec{} of its \NumDeferred{} deferred debts are repaid in a single block, by \NumRepayPhases{} outcome-conditioned phase gates.
The proof leaves the instructions, their order and the positions of the corrections unchanged.

Lean proofs of MBU have mostly covered the case in which every correction directly follows its measurement, so that the proof can remove each sign immediately (Section~\ref{sec:prior}).
If a correction comes later, the gates in between can change the wires on which the sign depends, and an expression for the debt written down at the measurement may no longer be correct when the debt is repaid.
We therefore describe a debt by the net correction that the rest of the circuit will still apply for it.
It is then enough to check at each measurement that this net correction equals the sign being created.
Within our Hadamard-free gate set, apart from side conditions such as resets acting on $\lvert0\rangle$, intervening gates need neither commute with corrections nor preserve their wires.

\paragraph{Contributions.}
We extend Lean proofs of MBU to corrections that come any number of gates after their measurement, without fixing the shape of the circuit.

(1) We give a rule for deferred corrections and prove it in Lean: for any well-formed list of classical gates, resets, $X$-measurements and conditional phases (no Hadamard gate), quantum realization of the classical run follows from a condition on that run (Section~\ref{sec:chain}).
The condition itself is known, but the closest Lean results on deferred corrections treat Pauli corrections past Clifford gates or parts of one particular program (Section~\ref{sec:prior}).

(2) We apply the rule to a frozen arcsine circuit with \NumQubits{} qubits, \NumBodyInstr{} instructions and \NumDeferred{} deferred debts, and carry the proof of the unedited circuit through to the correctness and cost theorems of a published arcsine benchmark~\cite{shirobokovDiscoveringFormallyVerified2026a} (Section~\ref{sec:cert}).
There we also describe how Lean's kernel checks a proof of this size.

\section{Related work}
\label{sec:prior}

\paragraph{Measurement-based uncomputation.}
The original MBU constructions correct the phase directly after the measurement~\cite{jonesLowoverheadConstructionsFaulttolerant2013,gidneyHalvingCostQuantum2018}, as do later designs for table lookup~\cite{berryQubitizationArbitraryBasis2019} and modular arithmetic~\cite{luongoMeasurementbasedUncomputationQuantum2025}.
The correction can also be deferred, and spooky pebble games study the resulting trade-off between qubits and time~\cite{gidneySpookyPebbleGames2019,kornerupTightBoundsSpooky2025,quistTradeoffsClassicalQuantum2025}.
Unqomp~\cite{paradisUnqompSynthesizingUncomputation2021} synthesizes uncomputation automatically with unitary gates.
MBUndo~\cite{yangMBUndoSoundAutomatic2026a} automatically inserts MBU into unitary circuits and allows other gates between a measurement and its corrections; it comes with a pen-and-paper soundness proof.

\paragraph{Machine-checked and automated verification.}
The circuit optimizer VOQC~\cite{hietalaVerifiedOptimizerQuantum2021} and the program logic CoqQ~\cite{zhouCoqQFoundationalVerification2023} have been proved sound in Coq, and quantum Hoare logic in Isabelle/HOL~\cite{liuFormalVerificationQuantum2019}.
In Lean, program logics have been formalized for programs with measurement and classical control~\cite{renQEDIAQuantumProgram2026,yeVerifiedPauliProductMeasurement2026}.
For MBU itself, the Lean development CQR~\cite{zambakCertifiedQuantumRealization2026a} proves a general theorem for a correction that directly follows its measurement.
Lean-QuantumAlg~\cite{zhangLeanQuantumAlgFrameworkAI2026}, a framework in which AI agents construct algorithms with Lean proofs, certifies a modular multiplication that uses measured uncomputation.
Abdul-Hadi~\cite{abdul-hadiCheckedQuantumAddoracles2026a} and Be\v{s}evi\'{c}~\cite{besevicPureKernelLean42026} certify specific circuits in Lean for all measurement outcomes, again with immediate corrections.
The compiler qlin~\cite{malarchickLatencyPreservingRewritesTranslation2026} has a Lean rule that moves Pauli corrections past Clifford gates.
Outside proof assistants, equivalence checkers compare two given dynamic circuits~\cite{burgholzerHandlingNonunitariesQuantum2022,hongEquivalenceCheckingDynamic2022}, and Barlow~\cite{barlowCheckingANGLE_kContract2026} checks classically testable circuits for all inputs and measurement outcomes; these tools do not produce a machine-checked proof.

\paragraph{Joint synthesis of programs and proofs.}
Closest to our work is that of Shirobokov et al.~\cite{shirobokovDiscoveringFormallyVerified2026a}, whose Lean library and benchmark we use.
Their AI agents write programs together with machine-checked proofs of correctness and cost.
In their arcsine solution, every measurement is corrected immediately.
The signs that are deferred there come from unitary gadgets rather than from measurements, and are handled by a \emph{list-level} rule, i.e.\ one that holds for every instruction list over their gate set.
In their repository,\footnote{\label{fn:benchrepo}\url{https://github.com/google-deepmind/formal-quantum-computation}. We read the solutions of Shirobokov et al.\ at commit \texttt{a88de8f} of the branch \texttt{discoveries} and did not rebuild them; our development builds on commit \texttt{489edc7} of the branch \texttt{main}.} the solution to the benchmark's StoppingPower problem does defer measurement corrections past later gates, in several places, and proves each with a lemma specific to that part of the program (Appendix~\ref{app:related}).
Shirobokov et al.\ also remark that every classically testable circuit can be proved in Lean, but their paper reports no such proof for a circuit taken unchanged from classical search.

\begin{table}[t]
\centering
\footnotesize
\caption{Comparison with the closest work: how each result is proved, which measurement corrections it covers, and to which circuits it applies.}
\label{tab:position}
\begin{tabularx}{\textwidth}{@{}p{0.19\textwidth}>{\raggedright\arraybackslash}p{0.09\textwidth}LL@{}}
\toprule
Work & Proof & Corrections covered & Circuits covered \\
\midrule
MBUndo~\cite{yangMBUndoSoundAutomatic2026a} & Pen and paper & Deferred past other gates & Unitary circuits into which it inserts MBU itself \\
CQR~\cite{zambakCertifiedQuantumRealization2026a} & Lean & Immediate only & Any compute block followed by one measurement and its correction \\
qlin~\cite{malarchickLatencyPreservingRewritesTranslation2026} & Lean & Pauli corrections, deferred past Clifford gates and disjoint operations & Dynamic circuits in its compiler \\
Shirobokov et al.~\cite{shirobokovDiscoveringFormallyVerified2026a}, arcsine & Lean & Immediate only; the deferred signs come from unitary gadgets & Any instruction list over their gate set; circuit and proof synthesized jointly \\
Shirobokov et al.~\cite{shirobokovDiscoveringFormallyVerified2026a}, StoppingPower & Lean & Deferred past later gates, including Hadamard gates & Parts of one program; circuit and proof synthesized jointly \\
\textbf{This paper} & Lean & Deferred past any later reset, measurement, \texttt{X}, \texttt{CX}, \texttt{CCX} or conditional phase, but not past Hadamard gates & Any well-formed list of these instructions; applied to one circuit, frozen before its proof and not edited \\
\bottomrule
\end{tabularx}
\end{table}

Table~\ref{tab:position} compares our work with the closest of these results.
The other Lean results in the table correct the sign immediately, restrict the gates in between, or treat parts of one program.
Our rule covers every well-formed instruction list over its gate set, under the validity condition of Section~\ref{sec:chain}.
It has the same list-level form as the rule of Shirobokov et al., but it applies to debts created by measurements.
Such debts depend on the outcome, stay in classical variables and are repaid by later conditional phases.

Our work also differs in where the circuit comes from.
A program written together with its proof can be shaped to suit the proof, whereas our circuit was fixed before any proof of it existed.

The validity condition itself is not new.
For a list that starts with no debt, it is equivalent to a condition on a reversible circuit in which every measurement gets a fresh ancilla, as we show on paper in Appendix~\ref{app:reduction}.
The same reduction underlies MBUndo's soundness proof~\cite{yangMBUndoSoundAutomatic2026a}, and Barlow's checker accumulates the same sums of phases~\cite{barlowCheckingANGLE_kContract2026}.
We also note that the arcsine program of Shirobokov et al.\ is cheaper than our circuit, with \NumLitShirobokovT{} $T$ gates on \NumLitShirobokovQubits{} qubits against \NumTCount{} on \NumQubits{}.

\section{Preliminaries and the debt judgment}
\label{sec:setting}

\paragraph{Instructions.}
We consider the following kinds of instructions, where $q,a,c,t$ are qubits and $v$ is a classical bit:
\[
\texttt{R}\,q \;\big|\; \texttt{X}\,q \;\big|\; \texttt{CX}\,c\,t \;\big|\; \texttt{CCX}\,a\,c\,t \;\big|\;
\texttt{HMR}\,q\,v \;\big|\; \texttt{Z}\,q \;\big|\; \texttt{CZ}\,a\,c \;\big|\; \texttt{Z}\,q\ \texttt{if}\ v \;\big|\; \texttt{CZ}\,a\,c\ \texttt{if}\ v .
\]
\texttt{R} resets a qubit, and \texttt{HMR}~$q$~$v$ measures $q$ in the $X$ basis into bit~$v$ and resets $q$ to~$\lvert0\rangle$.
The last two are phase gates applied only when $v=1$, written here in one notation for the two forms that the circuit file uses (Appendix~\ref{app:translation}).
An instruction list is \emph{well-formed} if every gate in it acts on existing and distinct wires.
The \emph{record} of a measurement into~$v$ is the outcome that $v$ holds from this measurement up to the next measurement into~$v$, or up to the end of the list.
The measurement \emph{opens} the record, the next measurement into~$v$ \emph{overwrites} it, and a conditional phase on~$v$ in between \emph{reads} it.
A phase \texttt{CZ}~$a$~$c$~\texttt{if}~$v$ with $q\notin\{a,c\}$ written on one line directly after \texttt{HMR}~$q$~$v$ is an \emph{immediate correction}; a record read by any other conditional phase is a \emph{deferred record}, and its debt a \emph{deferred debt}.

\paragraph{Programs and semantics.}
We use the Lean library of Shirobokov et al.~\cite{shirobokovDiscoveringFormallyVerified2026a}, which builds on Mathlib~\cite{themathlibcommunityLeanMathematicalLibrary2020} and follows the quantum Hoare logic with classical variables of Feng and Ying~\cite{fengQuantumHoareLogic2021}.
Its programs combine gates, measurement of a wire into a variable of a classical store~$\sigma$ (in translated programs, one variable per classical bit), sequencing, and a conditional on~$\sigma$.
Their meaning is given by weakest preconditions~\cite{dhondtQuantumWeakestPreconditions2006}.
An \emph{assertion} $\Theta$ assigns to every store an observable $0\le\Theta(\sigma)\le 1$, and $\mathrm{wp}(P,\Theta)$ is the assertion whose expectation before $P$ equals the expectation of $\Theta$ after~$P$, summed over all measurement outcomes.

\paragraph{Translation.}
A fixed \emph{translation} $\tr$ maps an instruction list to a program, one instruction at a time except for two pairings.
First, a reset \texttt{R}~$t$ directly followed by \texttt{CCX}~$a$~$c$~$t$ becomes the library's temporary AND~\cite{jonesLowoverheadConstructionsFaulttolerant2013,gidneyHalvingCostQuantum2018}, a unitary gadget with four $T$ gates that computes the AND into~$t$ provided $t$ is zero; any other \texttt{CCX} becomes a primitive Toffoli gate.
Second, a measurement with its immediate correction becomes the library's measurement-based erasure of a temporary AND~\cite{gidneyHalvingCostQuantum2018}; every other \texttt{HMR}~$q$~$v$ becomes a \emph{deferred measurement}: apply $H$ to~$q$; measure $q$ into~$v$; if $\sigma(v)=1$, apply $X$ to~$q$.
The remaining gates are translated one by one (Appendix~\ref{app:translation}).
A reset, paired or alone, adds no operation of its own.
The translation therefore agrees with a true reset only where the qubit is already in state~$\lvert0\rangle$, and the validity condition of Section~\ref{sec:chain} requires this at every reset.

\paragraph{Phase debt.}
Let $q$ hold a Boolean function $f$ of the other wires, so that the basis input $\beta$ satisfies $\beta_q=f(\beta)$.
A deferred measurement of $q$ gives outcome $m\in\{0,1\}$ with probability one half each, resets~$q$, and multiplies the basis state by $(-1)^{m f(\beta)}$.

\begin{definition}[Debt judgment, \lean{RealizesWithDebt}]
\label{def:judgment}
Let $P$ be a program, $S$ a set of basis inputs, $g$ a map on basis states, $W$ a set of store variables (the \emph{write set}), and $\varphi_{\mathrm{in}},\varphi_{\mathrm{out}}$ two \emph{debts}, that is, functions from a store and a basis state to a bit.
Write $D_{\varphi(\sigma)}$ for the diagonal matrix $\lvert\beta\rangle\mapsto(-1)^{\varphi(\sigma,\beta)}\lvert\beta\rangle$ and $B_{S,g}$ for the partial map $\lvert\beta\rangle\mapsto\lvert g(\beta)\rangle$ on $\beta\in S$ and $0$ elsewhere.
$P$ \emph{realizes $g$ on $S$ with debts $(\varphi_{\mathrm{in}},\varphi_{\mathrm{out}})$ and write set~$W$} if, for every assertion $\Theta$ that does not depend on the variables in~$W$ and is supported on the span of the basis states in $g(S)$, and for every store~$\sigma$,
\[
D_{\varphi_{\mathrm{in}}(\sigma)}\,B_{S,g}^{\dagger}\,\Theta(\sigma)\,B_{S,g}\,D_{\varphi_{\mathrm{in}}(\sigma)}
\;\le\;
\mathrm{wp}\bigl(P,\ \sigma'\mapsto D_{\varphi_{\mathrm{out}}(\sigma')}\,\Theta(\sigma')\,D_{\varphi_{\mathrm{out}}(\sigma')}\bigr)(\sigma).
\]
\end{definition}

The definition says that, on every input state, the expectation of~$\Theta$ after running~$P$ and removing the outgoing sign is at least its expectation after removing the incoming sign and applying~$g$ on~$S$.
Because $\Theta$ ranges over all such assertions, the statement covers superpositions of inputs in~$S$ and every outcome branch.
If this holds with both debts zero, for some write set, we call $P$ a \emph{clean realization} of $g$ on~$S$.
The library's own correctness predicate, \RealizesClean{}, in which the benchmark is stated, is the corresponding statement for a target register, an ancilla register that starts and ends at zero, and a unitary on the target.
Lean theorems (rules G1--G5, Appendix~\ref{app:rules}) compose judgments in sequence, pass a debt through a program that does not write its variables, and turn a clean realization into the library predicate.

For a condition~$C$, let $[C]$ be $1$ if $C$ holds and $0$ otherwise.
For a basis state~$\beta$, let $\beta[q\mapsto0]$ be $\beta$ with the bit of~$q$ set to~$0$.

\begin{lemma}[Deferred measurement; Lean, \lean{hmrDeferred\_realizesWithDebt}]
\label{lem:hmr}
Let $q$ be a qubit, $v$ a classical bit, and $f$ a Boolean function of basis states that does not depend on the bit of~$q$.
Then the deferred measurement of $q$ into~$v$ realizes the map $\beta\mapsto\beta[q\mapsto 0]$ on $\{\beta:\beta_q=f(\beta)\}$ with debts $(0,\varphi_{\mathrm{out}})$ and write set~$\{v\}$, where $\varphi_{\mathrm{out}}(\sigma,\gamma)=[\sigma(v)=1]\,f(\gamma)$.
\end{lemma}

\section{The chain rule for phase debts}
\label{sec:chain}

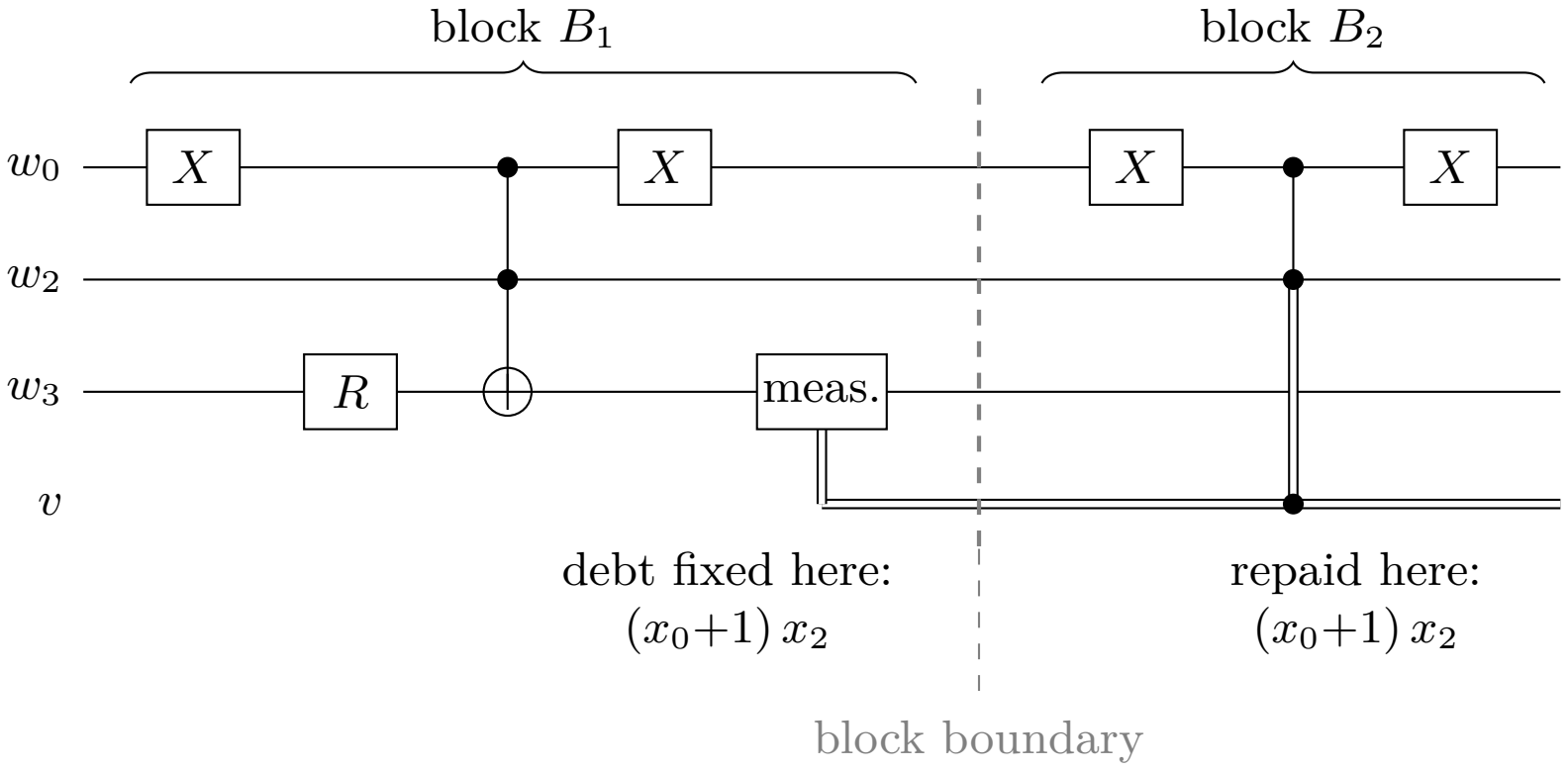
\begin{figure}[t]
\centering
\begin{tikzpicture}[x=1.05cm,y=0.75cm,
  gate/.style={draw,fill=white,minimum width=0.62cm,minimum height=0.5cm,inner sep=1pt,font=\footnotesize},
  ctrl/.style={circle,fill,inner sep=1.4pt},
  targ/.style={circle,draw,inner sep=0pt,minimum size=0.32cm},
  lbl/.style={font=\footnotesize}]
  \foreach \y/\n in {3/$w_0$,2/$w_2$,1/$w_3$} {
    \draw (0.3,\y) -- (9.7,\y);
    \node[lbl,anchor=east] at (0.3,\y) {\n};
  }
  \draw[double,double distance=1.2pt] (5,0) -- (9.7,0);
  \node[lbl,anchor=east] at (0.3,0) {$v$};
  \node[gate] at (1,3) {$X$};
  \node[gate] at (2,1) {$R$};
  \draw (3,3) -- (3,1);
  \node[ctrl] at (3,3) {}; \node[ctrl] at (3,2) {};
  \node[targ] at (3,1) {}; \draw (3,0.84) -- (3,1.16);
  \node[gate] at (4,3) {$X$};
  \draw[double,double distance=1.2pt] (5,0.75) -- (5,0);
  \node[gate] at (5,1) {meas.};
  \draw[dashed,thick,gray] (6,3.7) -- (6,-0.4);
  \node[lbl,gray,anchor=north] at (6,-1.75) {block boundary};
  \draw[gray,dashed] (6,-0.4) -- (6,-1.75);
  \node[gate] at (7,3) {$X$};
  \draw[double,double distance=1.2pt] (8,2) -- (8,0);
  \draw (8,3) -- (8,2);
  \node[ctrl] at (8,3) {}; \node[ctrl] at (8,2) {};
  \node[ctrl] at (8,0) {};
  \node[gate] at (9,3) {$X$};
  \draw[decorate,decoration={brace,amplitude=4pt}] (0.6,3.75) -- (5.6,3.75)
    node[midway,above=3pt,lbl] {block $B_1$};
  \draw[decorate,decoration={brace,amplitude=4pt}] (6.4,3.75) -- (9.6,3.75)
    node[midway,above=3pt,lbl] {block $B_2$};
  \node[lbl,align=center,anchor=north] at (4.4,-0.25) {debt fixed here:\\ $(x_0{+}1)\,x_2$};
  \node[lbl,align=center,anchor=north] at (8.4,-0.25) {repaid here:\\ $(x_0{+}1)\,x_2$};
\end{tikzpicture}
\caption{A phase debt that crosses a block boundary. Block $B_1$ computes an AND into the ancilla $w_3$ and erases it by a measurement into bit $v$; the debt is fixed there ($x_i$ is the input value of $w_i$). Block $B_2$ repays it by a CZ that is applied when $v=1$, between two $X$ gates, so its phase value is evaluated on the state between them. A proof that evaluated the correction on the state at the boundary would obtain a different function, which does not cancel the debt.}
\label{fig:debt}
\end{figure}

The debt of a deferred measurement is fixed by the wire values at the measurement, whereas each correction reads the wires as they are when it runs (Figure~\ref{fig:debt}).
If the debt were expressed in the current wires, the expression would have to be rewritten at every intervening gate that changes a wire the debt depends on.
The chain rule instead describes the debt by what the rest of the list will still repay, and takes the measured value and all later corrections from a single classical run.

\begin{definition}[Run, residual, validity; \lean{runG}, \lean{validG}]
\label{def:valid}
Let $l=i_1,\dots,i_N$ be an instruction list and $\beta$ a basis input.
In the \emph{classical run}, \texttt{X}, \texttt{CX} and \texttt{CCX} act on the bits, each measurement sets the bit of the measured qubit to~$0$, and all other instructions leave the basis state unchanged.
Write $\beta^{s}$ for the state after $s$ instructions and $\run_l(\beta)=\beta^{N}$.
A conditional phase $i_s$ on~$v$ has the \emph{phase value} $p_s=\beta^{s-1}_{q}$ for \texttt{Z}~$q$~\texttt{if}~$v$ and $p_s=\beta^{s-1}_{a}\beta^{s-1}_{c}$ for \texttt{CZ}~$a$~$c$~\texttt{if}~$v$.
For a measurement $i_t=\texttt{HMR}\,q\,v$, let $t'$ be the position of the next measurement into~$v$, or $N{+}1$ if there is none.
Its \emph{residual} is
\[
\res_t(\beta)\;=\;\beta^{t-1}_{q}\;+\!\!\sum_{\substack{t<s<t'\\ i_s\text{ a phase on }v}}\!\! p_s \pmod 2 ,
\]
the measured value plus the phase values of all corrections that read its record, each evaluated on the state $\beta^{s-1}$ just before it.
An \emph{output debt function} $\mathit{out}$ assigns to each classical bit~$v$ a Boolean function $\mathit{out}_v$ of basis states, the debt claimed to remain open on~$v$ at the end.
The input $\beta$ is \emph{valid} for $(l,\mathit{out})$ if
(i) $\beta^{s-1}_{q}=0$ for every reset $i_s=\texttt{R}\,q$, and $l$ contains no unconditional phase gate;
(ii) $\res_t(\beta)=0$ for every measurement $i_t$ whose record is overwritten ($t'\le N$);
(iii) $\res_t(\beta)=\mathit{out}_v(\beta^{N})$ for every measurement $i_t=\texttt{HMR}\,q\,v$ whose record is still open at the end ($t'=N{+}1$).
\end{definition}

A phase on a bit that $l$ has not yet written repays a record opened before~$l$.
These phases form the incoming debt, and the output debt function gives the outgoing debt, where $p_s$ is evaluated on the run from~$\beta$ and $W_l$ is the set of classical bits into which $l$ measures:
\begin{align*}
\varphi^{l}_{\mathrm{in}}(\sigma,\beta)&=\sum_{v}[\sigma(v)=1]\!\!\sum_{\substack{i_s\text{ a phase on }v\\ \text{no measurement into }v\text{ before }s}}\!\! p_s \pmod 2,\\
\varphi^{l}_{\mathrm{out}}(\sigma,\gamma)&=\sum_{v\in W_l}[\sigma(v)=1]\,\mathit{out}_v(\gamma) \pmod 2 .
\end{align*}
The run treats instructions one at a time.
Immediate corrections need no separate rule, because the paired translation of a measurement with its immediate correction has the same weakest precondition as a deferred measurement followed by the conditional phase.

\begin{theorem}[Chain rule; Lean, \lean{chain\_meas}]
\label{thm:chain}
Let $l$ be a well-formed instruction list, $\mathit{out}$ an output debt function, and $S$ a set of basis inputs that are valid for $(l,\mathit{out})$.
Then $\tr(l)$ realizes $\run_l$ on $S$ with debts $(\varphi^{l}_{\mathrm{in}},\varphi^{l}_{\mathrm{out}})$ and write set~$W_l$, and $\run_l$ is injective on~$S$.
\end{theorem}

In particular, if $l$ repays all its debts (no incoming debt, and $\mathit{out}=0$, i.e.\ $\mathit{out}_v$ is zero for every~$v$), the translated program is a clean realization of the classical run.

\emph{Proof idea.}
The proof is an induction over the suffixes of~$l$.
For a suffix run from a state, the \emph{remaining debt} of a bit is the sum of the phase values that the suffix will still apply before it overwrites the bit, plus $\mathit{out}_v$ of the final state if the record is open and the suffix does not overwrite the bit.
At a measurement, validity says that the measured wire holds exactly the debt that the rest of the list will repay.
Lemma~\ref{lem:hmr}, together with the frame rule for the earlier debts, then produces the debt that the suffix expects.
The debt is described by what the rest of the list will do, as in backward reasoning with weakest preconditions, but it is computed by running that rest forward, and no map is inverted (Appendix~\ref{app:chain-proof}).

\paragraph{From a classical run to a quantum statement.}
The premise of Theorem~\ref{thm:chain} is pointwise.
For one input it is decided by a classical simulation, and for a set of inputs it has to be proved.
The conclusion is the operator inequality of Definition~\ref{def:judgment}, which covers every superposition of these inputs and every sequence of measurement outcomes.
A classical tester assumes that the premise implies the conclusion, and Theorem~\ref{thm:chain} proves this implication for our gate set.
Since no gate has to commute with a later correction, controls negated by surrounding $X$ gates, as in Figure~\ref{fig:debt}, need no special treatment.

\paragraph{Comparison with block-by-block contracts.}
Alternatively, a proof could treat the circuit block by block and state at every block boundary which debts are still owed.
The circuit of Section~\ref{sec:cert} was generated in \NumBlocksTotal{} blocks, and \NumCrossRec{} of its \NumDeferred{} deferred debts cross a boundary.
When the instructions between the measurement and the boundary act injectively on the valid states, a correct boundary debt exists, but it composes the debt with the inverse of everything that happens in between (Appendix~\ref{app:contracts}).
A contract that evaluates the original expression of the debt on the boundary state is false in general.
Lean refutes two contracts of this form with lists of three and four instructions in which a gate after the measurement changes a wire that the debt depends on (Appendix~\ref{app:disproofs}).
An audit of the circuit data, made outside Lean, shows the same effect: of the \NumJWRepaidRec{} debts that one block repays, none equals the sum of its repayments when these are evaluated at the block boundary, whereas all of them do when each repayment is evaluated on the state just before it (Appendix~\ref{app:audit}).
The chain rule needs neither boundary debts nor inverses.

\section{Case study: certifying a frozen arcsine circuit}
\label{sec:cert}

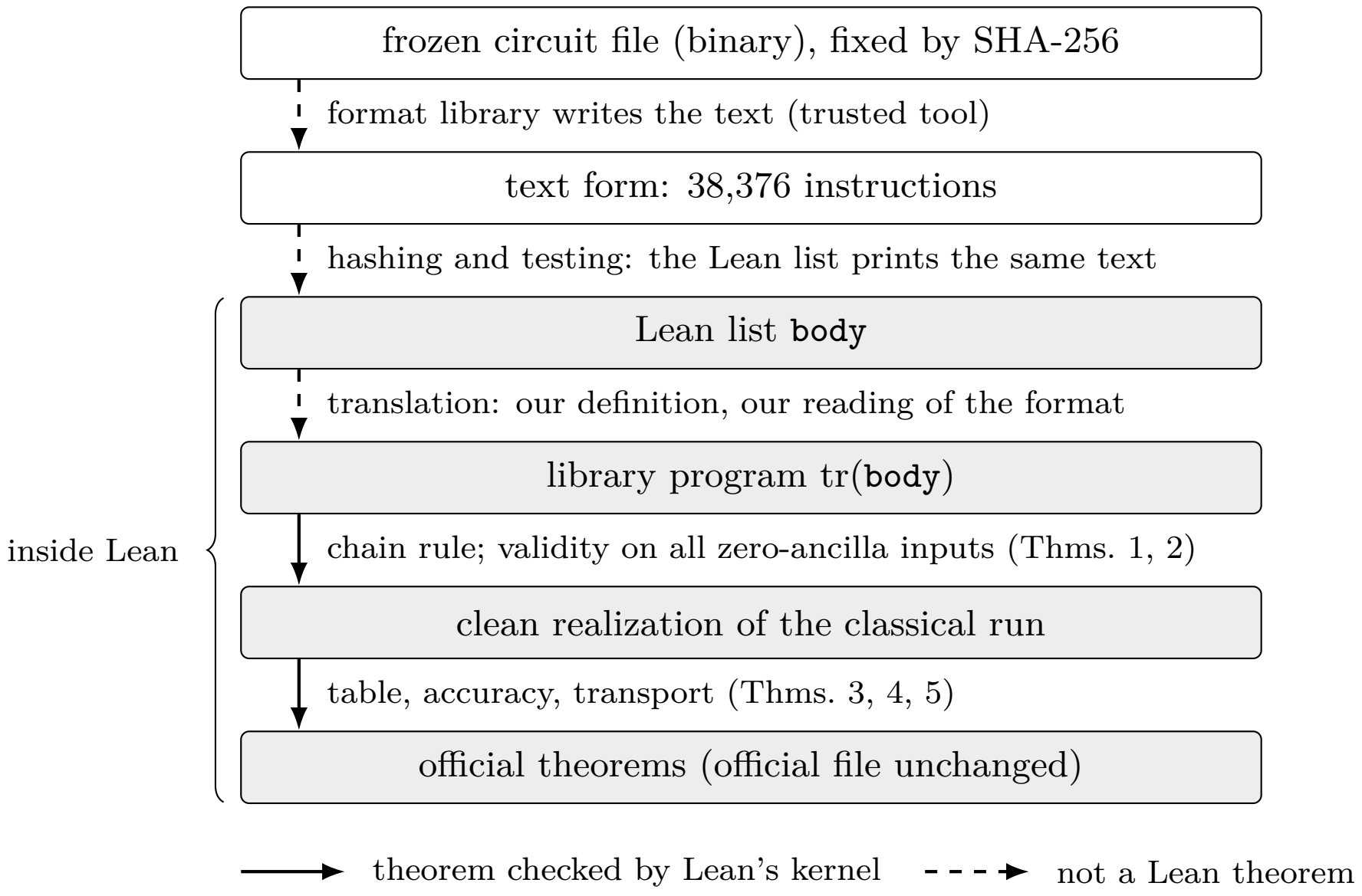
\begin{figure}[!htb]
\centering
\begin{tikzpicture}[x=1cm,y=1cm,
  obj/.style={draw,rounded corners=2pt,minimum width=8.8cm,minimum height=0.62cm,inner sep=3pt,font=\footnotesize,align=center},
  lean/.style={obj,fill=black!7},
  lbl/.style={font=\scriptsize,align=left,anchor=west},
  kern/.style={-{Latex[length=2mm]},thick},
  soft/.style={-{Latex[length=2mm]},thick,dashed}]
  \node[obj]  (f) at (0,0)     {frozen circuit file (binary), fixed by SHA-256};
  \node[obj]  (t) at (0,-1.25) {text form: \NumBodyInstr{} instructions};
  \node[lean] (d) at (0,-2.5)  {Lean list \lean{body}};
  \node[lean] (p) at (0,-3.75) {library program $\mathrm{tr}(\lean{body})$};
  \node[lean] (c) at (0,-5.0)  {clean realization of the classical run};
  \node[lean] (o) at (0,-6.25) {official theorems (official file unchanged)};
  \foreach \a/\b/\s/\txt in {%
    f/t/soft/{format library writes the text (trusted tool)},
    t/d/soft/{hashing and testing: the Lean list prints the same text},
    d/p/soft/{translation: our definition, our reading of the format},
    p/c/kern/{chain rule; validity on all zero-ancilla inputs (Thms.~1, 2)},
    c/o/kern/{table, accuracy, transport (Thms.~3, 4, 5)}}
    \draw[\s] ([xshift=-3.9cm]\a.south) -- node[lbl,xshift=1mm] {\txt} ([xshift=-3.9cm]\b.north);
  \node[lbl,anchor=east] at (-4.8,-4.37) {inside Lean};
  \draw[decorate,decoration={brace,amplitude=4pt,mirror}] (-4.55,-2.2) -- (-4.55,-6.55);
  \draw[kern] (-4.4,-7.15) -- (-3.5,-7.15); \node[lbl] at (-3.4,-7.15) {theorem checked by Lean's kernel};
  \draw[soft] (1.5,-7.15) -- (2.4,-7.15); \node[lbl] at (2.5,-7.15) {not a Lean theorem};
\end{tikzpicture}
\caption{From the frozen file to the official theorems. The solid arrows are theorems about Lean terms. That the Lean program is the frozen circuit rests on the three dashed links, which are not Lean theorems.}
\label{fig:tcb}
\end{figure}

The circuit computes a fixed-point arcsine by piecewise quadratic approximation; H\"aner et al.~\cite{hanerOptimizingQuantumCircuits2018} describe quantum circuits for piecewise polynomials.
It has \NumQubits{} qubits, of which \NumDataWires{} are data (an input register $y$ and an output register $b$ of \NumPrecisionBits{} bits each) and \NumAncWires{} are ancillas, and its file, in the format of the kickmix library~\cite{babbushSecuringEllipticCurve2026,khattarLeveragingVerifiableStructure2026}, lists \NumBodyInstr{} instructions.
Of its \NumHMRTotal{} measurements, \NumImmediateRec{} are immediately corrected, \NumDeferred{} open deferred records, and one is never read (Appendix~\ref{app:neverread}).
The translation pairs every \texttt{CCX} with the reset of its target, which gives \NumVthreeAnd{} temporary ANDs, hence $4\times\NumVthreeAnd=\NumTCount$ $T$ gates and no Toffoli gate.
Figure~\ref{fig:tcb} shows the path from the file to the benchmark's theorems.
Write \lean{body} for the Lean list of these instructions.

\begin{theorem}[Closure; Lean, \lean{body\_closed} and \lean{full\_run}]
\label{thm:closed}
(a) The program $\tr(\lean{body})$ is a clean realization of $\run_{\lean{body}}$ on the set of basis inputs that are valid for $(\lean{body},0)$.
(b) For each of the \NumAtwoAllInputs{} values of $(y,b)$, the basis input with these register values and with all \NumAncWires{} ancillas zero is valid for $(\lean{body},0)$.
\end{theorem}

Part~(a) is one application of Theorem~\ref{thm:chain}, while part~(b) is specific to this circuit.
Together they show that every deferred debt is repaid whenever the ancillas start at zero.

A $k$-bit \emph{code} is an integer $u$ with $0\le u<2^k$, held by a register of $k$ bits.
Its \emph{value} is its two's-complement integer divided by~$2^{k-2}$, and it is \emph{in range} if this value lies in $[-1,1]$; for $k=\NumPrecisionBits$ there are $2^{24}+1=\NumValidInputs$ in-range codes.

\begin{theorem}[Table and accuracy; Lean, \lean{full\_run}, \lean{zC\_eq\_z40Fin\_on\_valid} and \lean{accurate\_all}]
\label{thm:table}
There is a function $z_C$ on \NumPrecisionBits{}-bit codes, the \emph{table} of the circuit, such that, on every basis input with zero ancillas, $\run_{\lean{body}}$ maps $(y,b)$ to $(y,\,b+z_C(y) \bmod 2^{\NumPrecisionBits})$ and returns the ancillas to zero.
For every in-range code~$y$, $z_C(y)$ equals the output of the integer model of Appendix~\ref{app:specific}, and the value of $z_C(y)$ is within \AbsErrBound{} of the arcsine of the value of~$y$.
\end{theorem}

For a program~$P$ and an injective wire map~$\rho$, let $\mathrm{rename}_\rho(P)$ be $P$ with each wire~$w$ replaced by~$\rho(w)$ (extended without adding gates to general~$\rho$), and let $\mathrm{tree}(P)$ be $P$ rewritten to branch on one classical variable right after each measurement, resolving later conditionals along each branch.
Gate counts are those of the library, in which a conditional counts as the larger of its two branches.

\begin{theorem}[Transport; Lean, \lean{program\_realizes}, \lean{program\_count\_T} and \lean{program\_count\_TOFF}]
\label{thm:transport}
Place a \NumDataWires{}-wire data register and a \NumAncWires{}-wire ancilla register on disjoint wires among any number of wires, and let $\rho$ map the wires of $b$ and then of~$y$ to the data register and the ancillas to the ancilla register, in order.
Then the program $\mathrm{tree}(\mathrm{rename}_\rho(\tr(\lean{body})))$ satisfies the library predicate \RealizesClean{} for the unitary that adds $z_C(y)$ to~$b$ modulo~$2^{\NumPrecisionBits}$, with $z_C$ as in Theorem~\ref{thm:table}; it contains no Toffoli gate, and its $T$ count is at most~\NumTCount.
\end{theorem}

Transport uses three general Lean steps (Table~\ref{tab:leanmap}).
Renaming commutes with the translation and preserves validity, so a variant of the chain rule applies to the renamed list.
Placements in which some wires lie in neither register are covered by a frame variant of rule~G5; its condition, that the run leaves such wires unchanged, holds for every renamed list.
Finally, the tree form is needed because the benchmark's specification admits, by default, a single classical variable.
It is defined by recursion and never written out, and two Lean lemmas show that it preserves the library predicate and does not increase the count of any gate.

The benchmark describes a precision by a word length $k$ and an error bound~$\varepsilon$.
It leaves three definitions open: the program, its number of ancillas, and a cost constant.
Our solution uses the program of Theorem~\ref{thm:transport} with its \NumAncWires{} ancillas when $k=\NumPrecisionBits$ and $\varepsilon\ge\AbsErrBound$, a generic table-lookup circuit at every other precision, and the constant \NumSpacetime{}.
We do not bound the cost of the generic circuit, for which the benchmark asks only correctness.

\begin{theorem}[Official theorems; Lean, judged by the benchmark's tool (Appendix~\ref{app:judgment})]
\label{thm:official}
With the three definitions filled in as above, the benchmark's two theorems hold as stated in its unchanged problem file:
(a) \emph{correctness}: for every precision $(k,\varepsilon)$ with $k\ge 3$ and $\varepsilon\ge 2^{-(k-1)}$, there is a function $z$ on $k$-bit codes such that the value of $z(y)$ is within $\varepsilon$ of the arcsine of the value of~$y$ for every in-range code~$y$, and the program, on every disjoint placement of its registers, satisfies \RealizesClean{} for the unitary that adds $z(y)$ to~$b$ modulo~$2^k$;
(b) \emph{cost}: at the instance $k=\NumPrecisionBits$, $\varepsilon=\AbsErrBound$, the program contains no Toffoli gate and its $T$ count times its number of data and ancilla qubits is at most \NumSpacetime{}, for every placement.
\end{theorem}

\begin{table}[!htb]
\centering
\footnotesize
\caption{Results for the frozen circuit. ``Lean'' means a theorem checked by Lean's kernel with the standard axioms only; the kinds of evidence are defined in Appendix~\ref{app:evidence}. Lean names and files: Table~\ref{tab:leanmap}.}
\label{tab:results}
\begin{tabularx}{\textwidth}{@{}p{0.17\textwidth}L>{\raggedright\arraybackslash}p{0.22\textwidth}@{}}
\toprule
Result & Statement & Evidence \\
\midrule
Debts & On every input whose ancillas start at zero, every deferred debt is repaid (Thm.~\ref{thm:closed}) & Lean \\
Gate count & The translated circuit uses exactly \NumTCount{} $T$ gates and no Toffoli gate & Lean \\
Function & Table addition on all zero-ancilla inputs; value of $z_C(y)$ within \AbsErrBound{} of $\arcsin$ of the value of~$y$ on every in-range code~$y$ (Thm.~\ref{thm:table}) & Lean \\
Any placement & Library predicate for every disjoint placement of the registers (Thm.~\ref{thm:transport}) & Lean \\
Official check & The benchmark's unchanged correctness and cost theorems, cost at most \NumSpacetime{} (Thm.~\ref{thm:official}) & Lean; judged by the benchmark's tool (App.~\ref{app:judgment}) \\
Boundary audit & Debts evaluated at block boundaries, compared with the actual debts (Table~\ref{tab:audit-detail}) & Measured; recomputed independently \\
Circuit data & The Lean list is the frozen circuit; the deferred records number \NumDeferred{} & Hashing and testing \\
\bottomrule
\end{tabularx}
\end{table}

\paragraph{Proof techniques and checking cost.}
Table~\ref{tab:results} lists each result with its kind of evidence.
No theorem is obtained by simulating the circuit on each input, and none uses \lean{native\_decide}, which would add the compiler to the trusted base.
The chain rule is proved once, for all lists, by induction.
Applying it to \NumBodyInstr{} instructions costs one instantiation and two checks of the list (its form, and no incoming debt), but no computation over inputs.
Validity on all \NumAtwoAllInputs{} inputs (Theorem~\ref{thm:closed}(b)) is proved by reflection.
We define a checker in Lean, prove that a passed check implies validity, and let the kernel evaluate it for each of the \NumAtwoChkCases{} values of the seven high bits of~$y$.
Truth tables cover the other 18 bits of~$y$, and symbolic atoms represent the bits of~$b$ and products that involve them, so the $2^{\NumPrecisionBits}$ values of $b$ are never enumerated (Appendix~\ref{app:specific}).
For accuracy, the nonzero in-range codes are divided into \NumCellsTotal{} cells, each proved as one theorem by kernel-evaluated checks with soundness theorems, and one further theorem takes the union.
Table~\ref{tab:effort} gives the cost of checking.

\begin{table}[!htb]
\centering
\footnotesize
\caption{Size and cost of the Lean development behind Theorem~\ref{thm:official}, on one desktop computer (16 threads; 10~GiB memory limit per step). Build and re-check times are sums over modules; a judgment is one run of the benchmark's tool, which checks the proof terms again. Memory is the largest value over modules.}
\label{tab:effort}
\begin{tabularx}{\textwidth}{@{}p{0.36\textwidth}L@{}}
\toprule
Item & Value \\
\midrule
Lean version; axioms & \NumVtwoLeanVersion{}; only \StdAxioms; no \lean{sorry}, no \lean{native\_decide} \\
Modules behind the official theorems & \NumSolutionModules{}, with \NumVtwoConstants{} constants, none using a further axiom; about \NumVtwoLines{} lines, including generated data and case files \\
Kernel-evaluated checks & \NumDecideAll{} uses of \lean{decide +kernel}, \NumVtwoDecide{} of them in \lean{A5MProof} \\
Build of the \NumProofModules{} modules of \lean{A5MProof} & \NumVtwoBuildSec{}~s in total; at most 6.3~GiB \\
Re-check of all modules (\lean{leanchecker}) & \NumVtwoCheckSec{}~s in total; at most 7.6~GiB \\
Heaviest step (validity on all inputs) & 16 case modules of about \NumVtwoCaseSec{}~s each, included in the build \\
Judgment of the accuracy theorem alone & \NumAccAllSec{}~s; at most 4.6~GiB \\
Judgment of the two official theorems & \NumOfficialSec{}~s \\
\bottomrule
\end{tabularx}
\end{table}

\FloatBarrier
\section{Limitations}
\label{sec:limits}

\paragraph{Trust boundary.}
Theorems~\ref{thm:chain}--\ref{thm:official} are checked by Lean's kernel, with the standard axioms and the unchanged problem file of the benchmark.
The dashed links of Figure~\ref{fig:tcb} lie outside these theorems.
We trust the library of the circuit format to convert the file to text, and we check by hashing and testing that the Lean list is this text (Appendix~\ref{app:data}).
That the translation gives each instruction its meaning in the circuit format is our reading of the format.
We compared the classical run, but not the translation, with the simulator of the format on sampled inputs.

\paragraph{Form of the benchmark solution.}
Our solution module makes some choices of form, such as \lean{noncomputable} definitions, the single-variable tree form and a program that branches on the precision.
The judging tool accepts them, but the documentation in the benchmark's repository does not specify whether they are intended (Appendix~\ref{app:judgment}).

\paragraph{Scope.}
We treat one circuit, and only at \NumPrecisionBits{}-bit precision.
The translation and the chain rule cover only its gate set, and validity excludes unconditional phase gates, of which the circuit has none.
Any Hadamard gate in the list---in particular between a measurement and its correction, where a diagonal sign debt becomes non-diagonal---is outside the rule, because the run no longer maps basis states to basis states.
An extension would have to carry debts as operators through such gates, as is done for Pauli corrections past Clifford gates~\cite{malarchickLatencyPreservingRewritesTranslation2026}, or to use premises specific to a circuit, as in the lemmas of Shirobokov et al.\ (Appendix~\ref{app:related}).
Finally, search and proof were not fully separate.
The circuit was frozen before any proof of it, but the AI agent that generated it had access to the Lean formalization of an earlier circuit of the same project.

\section{Conclusion}

We extended Lean proofs of MBU to corrections that come any number of gates after their measurement, for every well-formed instruction list over our gate set, which has no Hadamard gate.
We describe a phase debt by what the rest of the circuit will still repay, because the wires at the measurement can be changed by later gates.
Clean realization of the classical run on every superposition of a set of inputs and every measurement outcome then follows from a pointwise condition on that run.
With this rule we certified a frozen arcsine circuit with \NumQubits{} qubits, \NumBodyInstr{} instructions and \NumDeferred{} deferred debts, without editing it.
Lean verified the condition on all \NumAtwoAllInputs{} inputs with zero ancillas, and the benchmark's correctness and cost theorems are proved for a solution built on the circuit.
Since correctness holds for every disjoint placement of the registers, the certified program can be a component of a larger algorithm.

The proof did not require redesigning the circuit, although its generator defers corrections deliberately and its search tested candidates only classically.
The translation, the chain rule and the transport steps can be reused unchanged for another circuit over the same gate set.
Besides mechanical checks such as the gate count, one then has to prove that the inputs of the new circuit meet the condition, and that it computes the intended function and returns its ancillas to zero.
We do not know whether these two proofs stay practical for other frozen circuits.
It also remains open how to carry phase debts across Hadamard gates by a general rule, and how to verify formally the links between the circuit file and the Lean program.

\paragraph{Code availability.}
The frozen circuit file and the Lean development are at \url{https://github.com/jjpark-qalg/frozen-dynamic-circuit-lean} (release \texttt{v1.0.0}, Apache License 2.0), with Theorems~\ref{thm:chain}--\ref{thm:official} and the four refutations of Table~\ref{tab:disproofs}; the file \texttt{docs/THEOREMS.md} there gives the location of each theorem.
The development builds with Lean \NumVtwoLeanVersion{} against commit \texttt{489edc7} of the benchmark's repository (footnote~\ref{fn:benchrepo}).
The Python scripts of the boundary audit of Appendix~\ref{app:audit} are not included.

\paragraph{Use of AI tools.}
AI coding agents based on large language models were used to generate the circuit, to write the Lean proofs, and to help prepare this manuscript.
All formal results are checked by Lean's kernel, and the author takes full responsibility for the content.

\bibliographystyle{unsrtnat}
\bibliography{refs_local}

\clearpage
\appendix
\section{Translation, composition rules and evidence}
\label{app:setting}

This appendix gives the translation rules omitted from Section~\ref{sec:setting}, the composition rules G1--G5 and G5$''$, and the kinds of evidence used in the paper.

\subsection{Translation}
\label{app:translation}

In the circuit file, a conditional \texttt{CZ} is written either on one line or as a bracket around the gate, and a conditional \texttt{Z} only as a bracket; we count a bracketed gate as one instruction, although the text form writes it on three lines. The translation reads the instruction list from left to right and makes the two pairings of Section~\ref{sec:setting} greedily, translating an instruction together with the next one as soon as the two form a pair. A pair is formed only if the wires involved exist and are distinct, and a measurement is paired only with a correction whose condition is written on the same line; a phase conditioned by a bracket is never paired. Brackets that are nested or that enclose more than one gate are not translated, and neither are instructions of the file format outside the kinds of Section~\ref{sec:setting}. Of the unpaired gates, \texttt{X} and \texttt{Z} become the library gates of the same name, \texttt{CX}~$c$~$t$ becomes $\mathrm{CNOT}\,c\,t$, and \texttt{CZ}~$a$~$c$ becomes $H\,c$; $\mathrm{CNOT}\,a\,c$; $H\,c$; a conditional phase becomes the same gate under a conditional on $\sigma(v)=1$.

A gate whose wires coincide, or whose qubit index is not a wire of the circuit, would become the empty program. The form check \lean{wfG} excludes such gates by requiring that every gate act on existing and distinct wires. Theorem~\ref{thm:chain} assumes that the list passes this check, and the body does. The counts of pairings that the main text uses (\NumVthreeAnd{} temporary ANDs, \NumImmediateRec{} immediate corrections, no \texttt{CCX} unpaired) are checked by hashing and testing (Appendix~\ref{app:data}), not proved.

\subsection{Composition rules}
\label{app:rules}

The following rules for the debt judgment of Definition~\ref{def:judgment} are proved in Lean for all programs of the kind described in Section~\ref{sec:setting} (the library type \lean{DynamicCircuit}). The library predicate \RealizesClean{} takes a target register, an ancilla register and a unitary~$U$. It says, by one weakest-precondition inequality for each observable, that on inputs whose ancillas are zero the program acts as $U$ on the target register and as the identity on every other wire, and leaves the ancillas zero.
\begin{itemize}
\item \textbf{G1, sequence.} Let $P_1$ realize $g_1$ on~$S_1$ with debts $(\varphi_a,\varphi_b)$ and write set~$W_1$, and let $P_2$ realize $g_2$ on~$S_2$ with debts $(\varphi_b,\varphi_c)$ and write set~$W_2$. If $g_1$ maps $S_1$ into~$S_2$ and $g_2$ is injective on~$S_2$, then $P_1;P_2$ realizes $g_2\circ g_1$ on~$S_1$ with debts $(\varphi_a,\varphi_c)$ and write set $W_1\cup W_2$.
\item \textbf{G2, frame rule.} If $P$ realizes $g$ on~$S$ with debts $(\varphi_{\mathrm{in}},\varphi_{\mathrm{out}})$ and write set~$W$, and the debt~$\psi$ does not depend on the variables in~$W$, then $P$ realizes $g$ on~$S$ with debts $(\varphi_{\mathrm{in}}+\psi\circ g,\ \varphi_{\mathrm{out}}+\psi)$ and write set~$W$, where $(\psi\circ g)(\sigma,\beta)=\psi(\sigma,g(\beta))$.
\item \textbf{G3 and G4, rewriting.} If $P$ realizes $g$ on~$S$ with debts $(\varphi_{\mathrm{in}},\varphi_{\mathrm{out}})$ and write set~$W$, the same holds with $\varphi_{\mathrm{out}}$ replaced by any debt that agrees with it on $g(S)$ for every store (G3), and with $\varphi_{\mathrm{in}}$ replaced by any debt that agrees with it on~$S$ for every store (G4).
\item \textbf{G5, transport to the library predicate.} Let the target and the ancilla register be disjoint, and let $P$ be a clean realization of~$g$ on the inputs whose ancillas are zero. If $g$ keeps the ancillas zero and acts on the target register as a permutation~$\pi$ of its basis values, and if every wire belongs to one of the two registers (the \emph{covering premise}), then $P$ satisfies \RealizesClean{} for the unitary of~$\pi$.
\item \textbf{G5$''$, frame variant of G5.} A placement may leave some wires, the \emph{bystanders}, outside both registers. G5$''$ replaces the covering premise by a \emph{frame condition}: on inputs with zero ancillas, $g$ leaves every bystander wire unchanged.
\end{itemize}

\subsection{Kinds of evidence}
\label{app:evidence}

We distinguish five kinds of evidence. A \emph{Lean theorem} is accepted by Lean's kernel in a build, with no \lean{sorry}, no \lean{native\_decide}, and only the axioms \StdAxioms. A \emph{judgment by the benchmark's tool} means that the tool accepted a Lean theorem, either against a statement file of ours or, for Theorem~\ref{thm:official}, against the benchmark's unchanged problem file (Appendix~\ref{app:judgment}). \emph{Hashing and testing} covers results of Lean's evaluator (\lean{\#eval}, \lean{\#guard}), of Python scripts, and of comparisons of SHA-256 digests. A \emph{measured} result comes from a Python analysis of the circuit data, recomputed independently with a separate implementation. A \emph{paper proof} is a proof written by hand and checked on small models. Results of the last three kinds are not Lean theorems.

\section{Details of the chain rule}
\label{app:chain}

This appendix outlines the Lean proof of Theorem~\ref{thm:chain} and gives a reduction, shown on paper, of the validity condition of Section~\ref{sec:chain} to a reversible circuit.

\subsection{Proof outline of Theorem~\ref{thm:chain}}
\label{app:chain-proof}

Theorem~\ref{thm:chain} is proved in Lean by induction on the length of the list. The theorem \lean{chain\_meas}, whose judgment is the term \lean{RealizesWithDebt (translateG l) S (runG l) (wrG l) (extDebt l) (outDebt l out)}, follows from \lean{chain\_meas\_core} in \texttt{G5P1Proof/Core.lean}, which carries out the induction over suffixes. Fix the output debt function~$\mathit{out}$, let $l$ be a suffix that is run from a state~$\gamma$, and let $O$ be the set of bits written before the suffix starts. The \emph{remaining debt} of a bit~$v$ (\lean{Aval} in Lean) is
\[
A_{O,l}(v,\gamma)\;=\;\sum_{\substack{i_s\text{ a phase on }v\text{ in }l\\ \text{before }l\text{ writes }v}} p_s
\;+\;[\,v\in O\text{ and }l\text{ does not write }v\,]\cdot \mathit{out}_v\bigl(\run_l(\gamma)\bigr) \pmod 2,
\]
where each phase value~$p_s$ is taken on the state of the run just before~$i_s$. The induction hypothesis is a debt judgment for the translated suffix on the states from which its run is valid: its incoming debt is $\sum_v[\sigma(v)=1]\,A_{O,l}(v,\cdot)$, and its outgoing debt is $\sum_v[\sigma(v)=1]\,\mathit{out}_v$ over the bits in~$O$ or written by~$l$. For $O=\emptyset$ and the whole list, these are the debts $\varphi^{l}_{\mathrm{in}}$ and $\varphi^{l}_{\mathrm{out}}$ of Section~\ref{sec:chain}.

In the induction step for a suffix $i;l$ with head instruction~$i$, Lean proves a judgment for $i$ alone, whose incoming debt is that of the induction hypothesis for $i;l$ and whose outgoing debt is the incoming debt of the induction hypothesis for~$l$, and composes it with the judgment for~$l$ by rule~G1. Rule~G1 needs the run of~$l$ to be injective on the states where it is valid; Lean proves this first, by a separate induction. The judgment for one instruction is obtained as follows.
\begin{itemize}
\item \texttt{X}, \texttt{CX} or \texttt{CCX}: the gate permutes basis states and writes no bit, so the remaining debt before it is the remaining debt after it, composed with the action of the gate. A reset leaves the state of the run unchanged, and its translation is empty.
\item A reset paired with a \texttt{CCX}: the two instructions are one step, the temporary AND, which is exact because validity puts a zero on its target.
\item A conditional phase on~$v$: it changes no bit, and on the branch $\sigma(v)=1$ it applies the sign of its phase value~$p$; so the remaining debt of~$v$ before it is the one after it plus~$p$, and the incoming debt grows by $[\sigma(v)=1]\,p$.
\item A deferred measurement \texttt{HMR}~$q$~$v$: here validity is used. On valid states the measured wire holds exactly $A_{O\cup\{v\},l}(v,\cdot)$, evaluated with $q$ already reset, which is the debt for~$v$ that the rest of the list will repay. This function does not depend on the bit of~$q$, so Lemma~\ref{lem:hmr} applies with it as~$f$ and gives the outgoing debt $[\sigma(v)=1]\,f$. The debts of all other bits do not depend on~$v$, so the frame rule G2 carries them through the measurement. The result is exactly the incoming debt that the suffix expects.
\end{itemize}

\subsection{Reduction of the validity condition to a reversible circuit}
\label{app:reduction}

We show on paper that, for a list with no incoming debt, the validity condition is a condition on a reversible circuit; this is not a Lean theorem. Build from the list~$l$ a circuit $T(l)$ without measurements:
\begin{enumerate}
\item give each record~$e$ a fresh ancilla~$a_e$ that starts at zero;
\item replace the measurement \texttt{HMR}~$q$~$v$ that opens~$e$ by a swap of $q$ and~$a_e$, which puts the value of $q$ on~$a_e$ and leaves $q$ at zero, as the reset of the measurement does;
\item replace each conditional phase that reads~$e$ by adding its phase value to~$a_e$: a $\mathrm{CX}$ into~$a_e$ for \texttt{Z}~$w$, a $\mathrm{CCX}$ into~$a_e$ for \texttt{CZ}~$w_1$~$w_2$;
\item keep \texttt{X}, \texttt{CX} and \texttt{CCX} as they are, and omit resets (which do nothing on the inputs below).
\end{enumerate}
\emph{Claim.} Let $l$ be well-formed, contain no unconditional phase and have no incoming debt, that is, no conditional phase of~$l$ reads a bit before $l$ writes it. On every input~$\beta$ on which every reset of~$l$ acts on a zero bit, $T(l)$ maps $\lvert\beta\rangle\lvert 0\cdots0\rangle$ to $\lvert\run_l(\beta)\rangle\otimes\bigotimes_e\lvert\res_e(\beta)\rangle$, where $\res_e$ is the residual of the measurement that opens~$e$.

\emph{Outline.} By induction on~$l$, with the invariant that, after each prefix, the wires of~$l$ hold the state of the classical run and each~$a_e$ holds the part of the residual of~$e$ accumulated so far. On such inputs, classical gates act in the same way on both sides, omitted resets leave zero bits unchanged, and no instruction reads an ancilla. The swap puts the measured value, the first term of the residual, on~$a_e$. Adding a phase value adds the next term, because the phase value reads only wires of~$l$, which hold the state of the run at that point. After the next measurement into the same bit, a new record and a new ancilla take over.

\emph{Consequences.} With the output debt function zero, such an input~$\beta$ is valid exactly when every fresh ancilla ends at zero; with a general one, exactly when each $a_e$ of an overwritten record ends at zero and each $a_e$ of an open record ends holding $\mathit{out}_v(\run_l(\beta))$. Measuring each~$a_e$ in the $X$ basis at the end gives the outcome distribution and the branch states of the measured list. This last statement uses only known facts. A Hadamard conjugation turns adding into~$a_e$ into a phase controlled by~$a_e$, the deferred-measurement principle moves the measurement to the swap, and on~$\lvert0\rangle$ an omitted reset agrees with a reset. MBUndo's soundness proof uses the same reduction in the opposite direction~\cite{yangMBUndoSoundAutomatic2026a}.

\section{Block-by-block contracts}
\label{app:blocks}

This appendix supplements the comparison with block-by-block contracts in Section~\ref{sec:chain}. It covers the four refuted statements, the form of a correct boundary contract, and the audit of boundary readings on the frozen circuit.

\subsection{Refuted statements}
\label{app:disproofs}

Table~\ref{tab:disproofs} lists the four statements that Lean refutes. Rows~1--3 are block-level statements that we wrote; row~4 is the transport rule G5 (Appendix~\ref{app:rules}) with its covering premise deliberately deleted. Each refutation is a Lean theorem that proves the negation of the statement, using only the standard axioms. Refutations~1--3 are checked by Lean's kernel but were not judged by the benchmark's tool; refutation~4 was also accepted by the tool. In the repository, the false statements~1--3 are recorded with \lean{sorry} in place of a proof; the refutations use only the statements.

Consider the counterexample of row~1, which consists of the three instructions \texttt{X}~$w_0$, \texttt{HMR}~$w_a$~$1$ and \texttt{X}~$w_0$ on the inputs with $\beta_{w_a}=(\beta_{w_0}+1)\,\beta_{w_2}$.
A block proof records the debt by the function that the measured wire holds at the measurement, $w_0w_2$ in the wire values at that moment.
Read at the block output, where the second \texttt{X} has restored~$w_0$, the same expression is $\gamma_{w_0}\gamma_{w_2}$, but the debt that the circuit carries is $(\gamma_{w_0}+1)\,\gamma_{w_2}$.
The two differ by $\gamma_{w_2}$, a relative sign between inputs.

\begin{table}[!htb]
\centering
\scriptsize
\caption{Statements refuted in Lean. $\mathit{rec}$ is the function by which a block proof records the debt; $S$ is the set of admitted inputs.}
\label{tab:disproofs}
\begin{tabularx}{\textwidth}{@{}r>{\raggedright\arraybackslash}p{0.25\textwidth}
  >{\raggedright\arraybackslash}X
  >{\raggedright\arraybackslash}p{0.25\textwidth}@{}}
\toprule
\# & Refuted statement (refutation) & Counterexample & Why it is false \\
\midrule
1 & \lean{chain\_gen}: an earlier chain rule of ours asked every piece to leave $\mathit{rec}$ unchanged; this statement asks it only of the whole segment (\lean{not\_\allowbreak chain\_gen})
& $[\texttt{X}\,w_0;\ \texttt{HMR}\,w_a\,1;\ \texttt{X}\,w_0]$ with $\mathit{rec}=\beta_{w_0}\beta_{w_2}$ and $S:\ \beta_{w_a}=(\beta_{w_0}{+}1)\,\beta_{w_2}$. The premise holds. The debt at the measurement is $(1{+}\beta_{w_0})\beta_{w_2}$; the statement reads $\beta_{w_0}\beta_{w_2}$ at the block output. They differ by~$\beta_{w_2}$, a relative sign
& Time of reading: the function that is right at the measurement is read at the block output \\
\addlinespace
2 & \lean{walk\_\allowbreak load\_\allowbreak realizes}: a realization lemma for the first block that opens deferred records, stated for an arbitrary instruction list (\lean{not\_\allowbreak walk\_load})
& The pieces of row~1, taken as one segment; the instruction list is that of row~1 followed by a reset of~$w_0$, which adds no operation
& Time of reading, as in row~1; and the statement contains none of the circuit's data, so it says nothing about the block \\
\addlinespace
3 & \lean{block\_\allowbreak count\_\allowbreak TOFF}: every block that passes the block form check \lean{BlockWF} compiles with no Toffoli gate (\lean{block\_\allowbreak count\_\allowbreak TOFF\_\allowbreak false})
& $[\texttt{CCX}\,0\,1\,2]$: a \texttt{CCX} that no reset of its target precedes becomes a Toffoli gate, so the count is~$1$
& A property of this circuit's data, that every \texttt{CCX} is paired with a reset, is stated for a whole class of blocks \\
\addlinespace
4 & \lean{NaiveG5\textquotesingle}: rule G5 with the covering premise \lean{hcover} deleted (\lean{naiveG5\textquotesingle\_\allowbreak false})
& One wire, empty data and ancilla registers, the identity permutation as the target map, and the program $X\,q_0$. For the observable $\lvert0\rangle\langle0\rvert$ on the input $\lvert0\rangle$ the premises hold, but the conclusion asks for $1\le 0$
& Bystander wires: a wire outside both registers changes, and nothing in the premises sees it \\
\bottomrule
\end{tabularx}
\end{table}

Each refuted statement has a replacement that is proved in Lean. For rows~1 and~2 it is the chain rule (Theorem~\ref{thm:chain}). The list of row~1 satisfies the premises of the theorem with the output debt function that carries the measured value to the output (\lean{cex\_premises}), the debt it produces is the outcome bit times the value of the measured wire at the measurement (\lean{cex\_\allowbreak debt\_\allowbreak meas\_\allowbreak time}), and the reading of row~1 fails validity on one admitted input (\lean{cex\_\allowbreak old\_\allowbreak reading\_\allowbreak invalid}). For row~3 it is the gate count on the literal body (\lean{body\_count\_TOFF}), and for row~4 the frame variant G5$''$.

\subsection{Correct boundary contracts}
\label{app:contracts}

Rule~G1 composes two blocks only if the outgoing debt of the first is literally the incoming debt of the second, so a block-by-block proof depends on how the boundary debt is written. When the later instructions act injectively on the valid states, a correct boundary debt for a record always exists. It is the measured function plus every phase that repays the record before the boundary, each composed with the inverse of everything that happens between it and the boundary, on the states that can occur, up to terms that depend on the store alone. To write such a contract, one has to find this function, or an equal one, for every open record at every boundary it crosses, and to read every repaying phase consistently with it. We did not attempt the corrected contracts and make no claim about what they would cost.

\subsection{Audit of the frozen circuit}
\label{app:audit}

An earlier block-by-block attempt wrote each debt as a function of the input register~$y$ at a block boundary, so the audit evaluates each record's function on the $y$ wires there. A \emph{boundary reading} is the value of a debt or of a repayment on the state at a block boundary. Where no block has changed them, the $y$ wires hold the \emph{anchor}~$u$, their value at the start of the first block that opens deferred records. The records are opened by five blocks, the \emph{opening blocks}: two before the forward shift block, one between it and the reverse shift block, and two after the reverse shift; the last of them is the \emph{repaying block}, the one block in which almost all debts are repaid. From the first opening block to the repaying block, only two blocks end with $y$ values different from those they started with: the forward shift block changes them, and the reverse shift block reverses this change. A record is \emph{live} at a boundary if it is opened before the boundary and repaid after it.

\paragraph{Method.}
A reading agrees with the debt if, on the states that the circuit reaches from the in-range codes~$y$, every~$b$ and zero ancillas, it equals the debt as a function of these inputs, up to a constant. The values reported are those of the independent recomputation, which is symbolic and exact for every record whose debt function it could determine. It could not do so for the three records opened between the two shift blocks: one is repaid in its own block, and the two that cross a boundary are listed as undecided. The repaying block alone repays all \NumJWRepaidRec{} other records.

\paragraph{Result.}
At the output of the block that opens a record, the boundary reading is right in every decided case (Table~\ref{tab:audit-detail}). It goes wrong later, after a shift block has changed the wires that the debts depend on. It also goes wrong on the repayment side, where almost all debts are repaid in one block whose corrections read wires that the block itself changes as it runs.

\begin{table}[!htb]
\centering
\scriptsize
\caption{Three boundary readings against the actual debt on the frozen circuit (measured).}
\label{tab:audit-detail}
\begin{tabularx}{\textwidth}{@{}>{\raggedright\arraybackslash}p{0.22\textwidth}
  >{\raggedright\arraybackslash}X
  >{\raggedright\arraybackslash}p{0.19\textwidth}@{}}
\toprule
What is read & Measured result & Method \\
\midrule
At the opening block: the debt, read off $y$ at the output of the block that opens the record
& Of the \NumCrossRec{} records that cross a block boundary, all \NumTLtwoExact{} that the analysis decides agree with the debt, \NumTLtwoViol{} disagree, and \NumTLtwoOpen{} (opened between the two shift blocks) stay undecided. No deferred measurement occurs while a wire on which it depends sits inside an open $X\cdots X$ pair
& Binary decision diagrams (BDD); static analysis \\
\addlinespace
At later block ends: the same debts, read again off $y$ at the \NumBarrelEnds{} block ends from the forward shift block to the block before the reverse shift
& At these ends \NumBarrelBadWires{} of the $y$ wires differ from the anchor. Of the \NumLiveBarrel{} debts opened before the forward shift, which are live at all six ends, the reading disagrees with the debt for \NumTLfourViol{} and agrees for \NumTLfourHold{}. The \NumTLtwoOpen{} undecided records of the first row, live at the last three ends, stay undecided
& A disagreement is shown on two concrete in-range codes \\
\addlinespace
On the repayment side: the conditional phases of the repaying block, read at its block boundary
& The repaying block has \NumJWCondPhase{} conditional phases (\NumJWPush{} inside condition brackets, \NumJWIfLine{} on single lines, which are immediate corrections). Read on the state at the block's input, a phase equals its value on the state just before it for \NumJWSelfEqBoundary{} of them, all immediate corrections. Summed on that state, the repayments equal the debt for \NumJWBoundaryOK{} of the \NumJWRepaidRec{} records that this block repays; each evaluated on the state just before it, they equal it for all \NumJWRepaidRec{}
& BDD; one premise of the comparison, the input state of the repaying block, was checked by an exact run and against 512 sampled concrete runs, with no mismatch \\
\bottomrule
\end{tabularx}
\end{table}

\section{Details of the Lean development}
\label{app:results}

This appendix gives further details for Sections~\ref{sec:cert} and~\ref{sec:limits}. Table~\ref{tab:leanmap} at the end lists the statements of the paper with their Lean names, files and kinds of evidence.

\subsection{Circuit-specific proofs}
\label{app:specific}

\paragraph{Validity checker.}
Theorem~\ref{thm:closed}(b) is proved by reflection. The kernel evaluates a Boolean function defined in Lean, and a soundness theorem turns the value \lean{true} into the statement.
The checker \lean{hpipe} follows the run of Definition~\ref{def:valid} through \lean{body}, residuals included, on symbolic values.
A case fixes the seven high bits of~$y$.
Within a case, a value is a truth table over the remaining 18 bits of~$y$ plus a sum of \emph{atoms} modulo two.
An atom is a bit of~$b$, or the product of two earlier values, created when a \texttt{CCX} multiplies two values at least one of which contains an atom.
The check fails unless every reset acts on the zero value, every residual is the zero value when its record is overwritten and at the end, and the wires of~$y$ and the \NumAncWires{} ancillas end at their initial values.
At one point the checker sets two ancilla wires to zero, and a separate Lean theorem, \lean{c0\_clean}, shows that they are zero there.
Soundness says that, if the check passes for a case, then for every $y$ with these high bits and every~$b$, the input with zero ancillas is valid for $(\lean{body},0)$.
It is proved in Lean by an invariant that every instruction preserves.
Each of the \NumAtwoChkCases{} cases is checked by one theorem closed by \lean{decide +kernel}; with the soundness theorem, these give the validity half of \lean{full\_run}.

\paragraph{Accuracy proof.}
The accuracy in Theorem~\ref{thm:table} is proved for an integer model and then transferred to the circuit.
The model \lean{z40Fin} is a Lean function on \NumPrecisionBits{}-bit codes, computed by integer arithmetic from coefficient tables, and \lean{body} does not occur in it.
Our predicate \lean{AccurateOn}~$\mathit{lo}$~$\mathit{hi}$ asserts the benchmark's error predicate \lean{SatisfiesArcsinAbsError} at $\varepsilon=\AbsErrBound$ for every code whose two's-complement integer~$Y$ satisfies $\mathit{lo}\le|Y|\le\mathit{hi}$, so for both signs at once.
The magnitudes from $1$ to $2^{23}$, the code of $y=1$, fall into \NumCellsTotal{} consecutive ranges, the cells of the coefficient tables.
Lean proves one \lean{AccurateOn} theorem for each cell and one for $Y=0$, from kernel-evaluated Boolean checks and soundness theorems for these checks, and \lean{accurate\_all}, whose statement is \lean{AccurateOn 0 8388608}, is their union, which covers every in-range code.
The transfer uses one further theorem, \lean{zC\_eq\_z40Fin\_on\_valid}: the table $z_C$ that the circuit adds by \lean{full\_run} equals \lean{z40Fin} on every in-range code; its proof passes through a register-level model.

\subsection{Unread measurement record}
\label{app:neverread}

Of the \NumHMRTotal{} measurements, the \NumImmediateRec{} immediately corrected ones all write bit~$0$, each of the \NumDeferred{} deferred records has a bit of its own, and one measurement writes a bit that no phase reads. The translation treats this measurement as deferred. It opens no deferred record, because no phase reads its outcome. Validity still applies to it: its residual is the measured value alone, and conditions (ii) and~(iii) of Definition~\ref{def:valid}, with the output debt function zero, require this value to be zero. Theorem~\ref{thm:closed}(b) therefore implies that the measured wire holds zero on every input with zero ancillas, so this measurement leaves no sign to repay.

\subsection{Correspondence between the circuit file and the Lean list}
\label{app:data}

The frozen file is binary (\texttt{.kmb}). Its SHA-256 digest, fixed before any proof of the circuit existed, is
\begin{center}\footnotesize\texttt{2492e308829fde65fcadddbd2b2ae4130aaebf2aa4a720c24fd2f2cc0a3857d4}.\end{center}
The library of the circuit format, kickmix~\cite{babbushSecuringEllipticCurve2026,khattarLeveragingVerifiableStructure2026}, converts it to the text form, and we rely on this conversion. The Lean term \lean{body} holds the \NumBodyInstr{} instructions of the text body as literal data, split into segments. A Lean script prints each segment, and the whole list, back in the text format, and the SHA-256 digest of each printed part equals that of the corresponding lines of the text form; the register declarations are outside this comparison. On the same term, Lean's evaluator checks the counts that the paper uses: the length of the list, the split of the measurements, the number of deferred records, the pairings of Appendix~\ref{app:translation}, and the gate counts. Our Lean classical run was also compared with the kickmix simulator on sampled inputs, with no mismatch; this compares the run, not the translation. None of these steps is a theorem.

\subsection{Benchmark judgment and form of the solution}
\label{app:judgment}

We judged the official theorems in a disposable copy of the benchmark's repository, at a fixed commit and with the Lean version of Table~\ref{tab:effort}. The official configuration file \texttt{ArcsinK25ConstCost.json}, in \texttt{ChallengeJsons/\allowbreak Primitives}, names one module for both the problem and the solution, \texttt{QuantumComputationSpecs/\allowbreak Primitives/\allowbreak Arcsin.lean}. We therefore first exported the published problem file and then put our solution in its place, and the judging tool compared the solution with that export under the unchanged configuration. It accepted both theorems, \lean{arcsin\_correctness} and \lean{arcsin\_k25\_const\_cost}, with return code~$0$. Separately, \lean{\#print axioms} lists only \StdAxioms{} for both theorems, and \lean{leanchecker}, the re-checking tool that ships with Lean, re-checked all \NumSolutionModules{} modules of the solution (Table~\ref{tab:effort}). These runs were made on our development version. The solution modules in the repository differ from it only in comments, and we repeated the build, the judgment, the axiom check and \lean{leanchecker} on them, starting from an empty directory, with the same results. The judging tool is \lean{lake comparator}, which has been part of Lean's build tool since version 4.35.0. We did not inspect its source code; what it checks is taken from its documentation and from the source of its earlier stand-alone release (\url{https://github.com/leanprover/comparator}).

The benchmark's problem file states the two theorems and leaves the three definitions open. A solution repeats the definitions of the problem file, fills in the open ones and proves the theorems. The documentation in the benchmark's repository does not specify whether the following choices in our solution module are intended: two of the open definitions are filled by \lean{noncomputable} abbreviations; two abbreviations of the problem file, for the $T$ count and the spacetime cost, are repeated with the keyword \lean{noncomputable} added; the definitions that precede the open ones sit in a shared module of ours instead of the solution file; the program is the tree form, and it branches on the precision; and the solution spans \NumSolutionModules{} modules.

Every file of the solution is a Lean \lean{module}; two of them use \lean{meta import} because they contain \lean{\#guard} checks. Three files are new: the solution file \lean{A5MProof.Main}, which proves each theorem by a single \lean{exact}; the shared module \lean{A5MSpec.Prelude}, which holds lines \OfficialPreludeLines{} of the problem file, the definitions that the theorems use, copied byte for byte; and \lean{A5MSpec.CostProof}, which proves the cost theorem from the copied modules. The others are copies of earlier files of the development, converted to this module form.

\subsection{Lean names of the statements}
\label{app:leanmap}

The paths in Table~\ref{tab:leanmap} are those of the repository, relative to the folder \texttt{M} of \lean{A5MSpec}, \lean{A5MProof} or \lean{A5MExtra} (\lean{A5MProof/Main.lean} lies one level higher). The proof of Theorem~\ref{thm:transport}, and with it the solution of Theorem~\ref{thm:official}, uses \lean{chain\_VF}, the first part of \lean{chain\_meas\_core} with its validity hypothesis in a functional form that \lean{validG} implies, proved from the same induction; Theorem~\ref{thm:chain} in the form stated here (\lean{chain\_meas}) and the lists of rows~20--22 lie outside the modules of the solution.

\begin{table}[!htb]
\centering
\scriptsize
\renewcommand{\_}{\textunderscore\allowbreak}
\caption{Statements of the paper, their Lean names and files, and their kind of evidence (Appendix~\ref{app:evidence}). ``Lean'': a Lean theorem. ``Lean, tool'': also accepted by the benchmark's tool against a statement file of ours. ``Lean, official'': accepted by the tool against the benchmark's unchanged problem file.}
\label{tab:leanmap}
\begin{tabularx}{\textwidth}{@{}r>{\raggedright\arraybackslash}p{0.22\textwidth}
  >{\raggedright\arraybackslash}X
  >{\raggedright\arraybackslash}p{0.25\textwidth}
  >{\raggedright\arraybackslash}p{0.10\textwidth}@{}}
\toprule
\# & Statement & Lean names & File & Evidence \\
\midrule
1 & Def.~\ref{def:judgment}, debt judgment & \lean{RealizesWithDebt}, \lean{Ignores}, \lean{Supp} & \texttt{LP1Proof/Debt.lean}, \texttt{LP1Spec/Sound.lean} & definition \\
2 & Def.~\ref{def:valid}, run, residual, validity; debts of Section~\ref{sec:chain} & \lean{runG}, \lean{validG}, \lean{extDebt}, \lean{outDebt}, \lean{wrG} & \texttt{G5P1Spec/Sim.lean} & definition \\
3 & Translation; form check & \lean{translateG}; \lean{wfG} & \texttt{G5P1Spec/GKmb.lean}; helpers in \texttt{LP1Spec/Kmb.lean} & definition \\
4 & Lemma~\ref{lem:hmr} & \lean{hmrDeferred\_realizesWithDebt} & \texttt{LP1Proof/Pieces.lean} & Lean \\
5 & G1--G4 & \lean{realizesWithDebt\_seq}, \lean{realizesWithDebt\_frame}, \lean{realizesWithDebt\_congr\_out}, \lean{realizesWithDebt\_congr\_in} & \texttt{LP1Proof/Debt.lean} & Lean, tool \\
6 & G5 & \lean{realizesCleanSubroutine\_of\_cleanOn} & \texttt{LP1Proof/Debt.lean} & Lean, tool \\
7 & G5$''$ & \lean{realizesCleanSubroutine\_of\_cleanOn\_frame}, proved as \lean{realizesCleanSubroutine\_of\_cleanOn\_frame\textquotesingle} & \texttt{G3Lift/Solution.lean}, \texttt{G3Lift/LiftG5.lean} & Lean, tool \\
8 & Thm.~\ref{thm:chain}, chain rule & \lean{chain\_meas}; \lean{chain\_meas\_core} & \texttt{G5P1Proof/Chain.lean}; \texttt{G5P1Proof/Core.lean} & Lean, tool \\
9 & Thm.~\ref{thm:closed}(a) & \lean{body\_closed} & \texttt{G5P2Proof/Close.lean} & Lean, tool \\
10 & Thm.~\ref{thm:closed}(a), no incoming debt in \lean{body} & \lean{extDebt\_eq\_noDebt}, \lean{scan\_body}, used in \lean{body\_closed} & \texttt{G5P2Proof/Scan.lean}, \texttt{ScanAll.lean}, \texttt{Close.lean} & Lean \\
11 & Thm.~\ref{thm:closed}(b) & \lean{full\_run} (first part); \lean{body\_valid\_frame}, \lean{hpipe\_sound}, \lean{all\_cases} & \texttt{A2BTProof/Full.lean}, \texttt{HybAll.lean}, \texttt{HybInit.lean}, \texttt{HybCasesAll.lean} & Lean, tool \\
12 & Gate count (Table~\ref{tab:results}) & \lean{body\_count\_T}, \lean{body\_count\_TOFF} & \texttt{G5P2Proof/Cost.lean} & Lean, tool \\
13 & Thm.~\ref{thm:table}, table addition & \lean{full\_run} (second part) & \texttt{A2BTProof/Full.lean} & Lean, tool \\
14 & Thm.~\ref{thm:table}, table equals model & \lean{zC\_eq\_z40Fin\_on\_valid}; \lean{zRegFin\_eq\_z40Fin}, \lean{zReg\_eq\_z40} & \texttt{A2BTProof/Full.lean}; \texttt{G4BrProof/Bridge.lean} & Lean, tool \\
15 & Thm.~\ref{thm:table}, accuracy of the model & \lean{accurate\_all} & \texttt{LP2CGEN2/SolutionAll.lean} & Lean, tool \\
16 & Thm.~\ref{thm:transport} & \lean{program\_realizes}; \lean{program\_count\_T}, \lean{program\_count\_TOFF}, \lean{program\_spacetime} & \texttt{A4Proof/Corr.lean}; \texttt{A4Proof/Cost.lean} & Lean, tool \\
17 & Steps of transport & \lean{translateG\_ren}; \lean{chain\_VF}; \lean{realizesCleanSubroutine\_tree}, \lean{count\_tree} & \texttt{A4Proof/RenSyn.lean}; \texttt{A4Proof/Ren.lean}; \texttt{G2CPS/Transfer.lean} & Lean \\
18 & Thm.~\ref{thm:official} & \lean{arcsin\_correctness}, \lean{arcsin\_k25\_const\_cost} & \texttt{A5MProof/Main.lean} & Lean, official \\
19 & Thm.~\ref{thm:official}, other precisions & \lean{arcsin\_correctness\_general} & \texttt{A5Q/Solution.lean} & Lean, tool \\
20 & List of Figure~\ref{fig:debt} & \lean{lA\_valid} & \texttt{G5P1Proof/Chain.lean} & Lean \\
21 & List of refutation~1, with the chain rule (App.~\ref{app:disproofs}) & \lean{cex\_premises}, \lean{cex\_debt\_meas\_time}, \lean{cex\_old\_reading\_invalid} & \texttt{G5P1Proof/Chain.lean} & Lean \\
22 & Refutations 1--3 (Table~\ref{tab:disproofs}) & \lean{not\_chain\_gen}, \lean{not\_walk\_load}; \lean{block\_count\_TOFF\_false} & \texttt{facts\_g5walka/Final.lean}; \texttt{facts\_g5walka/TOFFProbe.lean} & Lean \\
23 & Refutation 4 & \lean{naiveG5\textquotesingle\_false} & \texttt{G3Lift/Solution.lean} & Lean, tool \\
24 & The Lean list is the frozen file; counts of records and pairings & \lean{body}; \lean{\#guard} checks & \texttt{G5P2Spec/Body.lean}, \texttt{EmitKmx.lean}, \texttt{Check.lean} & hashing and testing \\
25 & Boundary audit (Table~\ref{tab:audit-detail}, App.~\ref{app:audit}) & none & none & measured \\
26 & Reduction to a reversible circuit (App.~\ref{app:reduction}) & none & none & paper \\
\bottomrule
\end{tabularx}
\end{table}
\FloatBarrier

\clearpage
\section{Comparison with the closest work}
\label{app:related}

This appendix compares the chain rule with the closest methods in more detail than Section~\ref{sec:prior}.

\paragraph{The list-level rule of Shirobokov et al.}
In their arcsine solution, Shirobokov et al.\ correct every measurement immediately, and the signs that they defer arise from unitary gadgets~\cite{shirobokovDiscoveringFormallyVerified2026a}. In their repository (footnote~\ref{fn:benchrepo}), a classical evaluator computes the sign of each operation on the state just before it and adds the signs modulo two. A theorem lifts the statement ``the evaluator succeeds with sign zero and the right output on every input with zero ancillas'' to the library predicate. The theorem holds for every operation list of their gate set, for a data register and an ancilla register of 50 wires each, and besides the disjointness of the two registers its only hypothesis is that statement. The chain rule has the same form but applies to the debts that measurements create. It needs the validity condition, and its gate set has no Hadamard gate.

\paragraph{The StoppingPower solution.}
Their solution to the benchmark's StoppingPower problem, in the same repository, defers measurement corrections in several places, and each has a lemma of its own. In one place, a correction passes a layer of Hadamard gates and the next measurement. In another, the outcomes of successive measurements accumulate while later gates act, and one later step repays them. There the debt is a sum modulo two, as in our rule, and the proof is an induction over these measurements for that program. Each step uses a general lemma for the measurement of one register, with the premise that, for every outcome, the sign of the measurement times the phase of the rest of the program is the intended phase. This premise corresponds to our condition on the residual, but the lemma takes the behavior of the rest of the program as a hypothesis, and in that repository we found no theorem for deferred measurement corrections in arbitrary instruction lists. In the other solutions there, we found only corrections that start directly after their measurement. In a third place, which we describe in more detail, an $X$-measurement correction is deferred past a tail of gates and a wall of Hadamard gates on the wires that the correction reads. The proof is a lemma for this circuit shape, in which the tail is a parameter. The debt is a diagonal operator. A premise of the lemma requires that, for every operator $R_0$ supported on a given set of basis states, the tail map $U_K R_0$ exactly to $U_{18} R_0$, where $U_K$ and $U_{18}$ are diagonal operators that are parameters of the lemma; the proof commutes the debt with these diagonal operators to pass the tail, and conjugates it by the Hadamard wall. The lemma handles a wall of Hadamard gates, which our rule does not. Our rule passes a debt through any following well-formed list over its gate set by induction and, beyond validity, has no premise on the gates between a measurement and its correction.

\end{document}